# Optically-induced Increase of Magnon Coherence Time at Room Temperature

V. Wiechert[1], A. Meo[2], M. Carpentieri[2] , G. Finocchio[3*], N. Sellati[4], L. Benfatto[4] and D. Bossini[1 †]

[1]Department of Physics and Center for Applied Photonics, University of Konstanz, D-78457 Konstanz, Germany

[2]Department of Electric and Information engineering, Politecnico di Bari, I-70125 Bari, Italy

[3]Department of Mathematical and Computer Sciences, Physical Sciences and Earth Sciences, University of Messina, I-98166 Messina, Italy

[4]Department of Physics, “Sapienza” University of Rome, P.le A. Moro 5, 00185 Rome, Italy

[†]davide.bossini@uni-konstanz.de
[*] gfinocchio@unime.it

**Quantum technologies are called to revolutionize the processing of digital data. Collective magnetic excitations, namely *spin waves* or *magnons,* are promising for quantum information in solid-state platforms, offering scalability and integrability advantages[1], even at room temperature. The possibility to drive, manipulate and read magnons via light pulses adds potential for high-frequency and ultralow power consumption quantum technologies[2,3], compatible with fibre optics data transfer. However, the literature critically shows that the optical stimulus is detrimental for magnon coherence time[4–7], due to undesired photoinduced scattering channels between magnons and the environment. This has been a limiting factor for the implementation of magnons in quantum technologies. Here we demonstrate experimentally that laser pulses can extend the coherence time of photoinduced magnons at room temperature in bulk hematite, a rare-earth-free antiferromagnet abundant in nature. The increase of coherence time arises from an optical nonlinear renormalization of the magnon self-energy, which we reproduce quantitatively both via semi-classical macrospin numerical simulations, and via a microscopic many-body diagrammatic approach. Our findings strengthen the possibility of magnons to play a leading role in the quantum technology revolution.**

The coherence time is arguably the key parameter to define the performance of a physical platform for quantum data processing[8,9]. State-of-the-art quantum computers rely on highly engineered and pure systems (e.g. isolated atoms), in which coherence is protected by strongly isolated environments, such as ultrahigh vacuum and ultracold (millikelvin temperature) conditions. Solid-state platforms functioning at ambient temperature and pressure would provide quantum technologies a major leap in scalability and integrability. Magnons are promising candidates as both carriers of quantum-information and probe of quantum effects in solids[1]. Recent remarkable research efforts succeeded in increasing the magnon coherence time[1], although at the cost of cooling the material down to millikelvin temperature. In this framework, the demonstrated capability of laser pulses to induce, manipulate and detect THz magnons [3–5,10–17], even with limited energy dissipation[5,16,18–21], provides perspectives for high-frequency and ultralow power consumption quantum technologies [2,3]. However, employing light is a double-edged sword.

On one hand it enables the nonlinear control of magnons and compatibility with fiber-optics based data transfer schemes. On the other hand, it reduces the magnon coherence time[4–6], due to optically activated additional and undesired scattering channels between spins and other degrees of freedom. Despite the variety of demonstrations of optical nonlinear control of magnon properties (frequency[4,5,10,16], coherent control of amplitude and phase[6,19], coupling to other magnon and phonon modes[22–25]) a light-induced suppression of magnon decoherence, i.e. lengthening of the magnon coherence time, has crucially not been demonstrated yet.

Striving for this goal, we naturally turn our attention to the non-resonant impulsive stimulated Raman scattering (ISRS). In the conventional pump-probe experimental scheme, ISRS can be employed to launch coherent magnons while leaving the magnetic coherence time largely unaffected[26,27]. The resulting spin dynamics can generally be described in terms of a simple harmonic oscillator[18,26,28,29], as in this approach the dominant harmonic magnetic response hides anharmonicities and non-linear magnetic interactions.

The effect we seek is a direct laser-induced modification of an oscillator property (i.e. coherence time) and, thus, can appear exclusively in anharmonic nonlinear magnon dynamics. The two-dimensional (2D) spectroscopy is an experimental method enabling to neatly separate and quantify the nonlinear contribution to photoinduced dynamics[23–25]. Here we implement 2D spectroscopy while retaining ISRS as excitation mechanism, in combination with a magneto-optical detection of spin dynamics. Our scheme is able to isolate a seventh-order nonlinear contribution to laser-driven optical response, that is tied to anharmonic magnon-magnon interactions. With this approach we observe a photoinduced increase of the magnon coherence time in comparison with spin dynamics detected in the conventional pump-probe scheme (harmonic regime).

Our results are obtained in $\alpha\text{-}Fe_2O_3$ (hematite) single crystal, an antiferromagnetic (AFM) material widely available in nature, with high ordering temperature ($T_N \sim 960$ K[30] ). The magnon dispersion relation has two branches and, thus, two different magnon modes optically accessible at the Brillouin zone centre (Fig. 1a). At room temperature hematite displays a weak-ferromagnetic equilibrium state with canted magnetic sublattices due to the Dzyaloshinskii-Moriya interaction (Fig. 1c). In addition, its transmissivity spectrum (Fig. 1b) reveals a region of relative transparency opening at 1100 nm and extending towards longer wavelengths. By tuning the photon energy of both pump and probe laser beams into this region, the best conditions for non-resonant magnon pumping via ISRS are met[26,27]. All experiments were performed at room temperature and by applying an external magnetic field $H_{sat} = 250$ mT, which saturates the magnetisation, ensuring that the time-resolved measurements are performed under stroboscopic conditions[10].

The first step of our experimental investigation is based on magneto-optical one-dimensional pump-probe experiments, with both laser beams spectrally tuned to the transparency region (Fig. 1b). Spin dynamics is magneto-optically detected by tracking the ellipticity of the probe polarization given by magnetic linear birefringence[31] in the geometry shown in Fig. 1c, where only “pump 1” is present. The signal (Fig. 1d) reveals the excitation of two coherent eigenmodes with frequencies equal to $\omega_{qFM} = 24$ GHz and $\omega_{qAFM} = 170$ GHz, respectively the quasi-ferromagnetic (qFM) and quasi-antiferromagnetic (qAFM) magnon resonances at the centre of the Brillouin zone, shown in Fig. 1a and well characterised in the literature[31,32]. The amplitude of the qAFM mode scales linearly with the excitation intensity $\mathrm{E}_{\mathrm{pu}}^2$ (Fig. 1e) and the oscillation phase is periodically modulated (Fig. 1f) as a function of the pump polarization (see Methods for details of the data analysis). Extended Data Fig. 6 reports the time-resolved data and trends corresponding to the qFM mode. Together, the experimental evidence identifies ISRS as the driving mechanism for both magnon modes[6,27,33,34], consistent with previous reports of impulsive magnon generation by mid-infrared laser pulses in hematite[10]. As aforementioned, ISRS experiments on magnons, not limited to hematite, have been successfully interpreted within the framework of harmonic spin dynamics[6,27,35].

We set up an ISRS 2D spectroscopy experiment. Pulses from an additional excitation beam (“pump 2” in Fig. 1c), identical replica of “pump 1”, impinge on the sample with a delay τ relative to the pulses of “pump 1” (see Methods for details of the experimental setup and protocol). The two pump beams have the same linear polarization. The 2D spectroscopy scheme requires scanning both the pump-probe delay (t) and the pump 1-pump 2 delay (τ). Figure 2 displays the spin dynamics induced by pump 1 (panel a, “$S_A$”), pump 2 (panel b, “$S_B$”), and their combined excitation (panel c, “$S_{AB}$”), together with the corresponding nonlinear response $S_{NL} = S_{AB} - S_A - S_B$ (panel d, “$S_{NL}$”). Figures 2a and 2b are consistent with the single-pump dynamics reported in Fig. 1d. On the other hand, the simultaneous presence of both pump fields induces additional components to the combined response (Fig. 2c), which we isolate (Fig. 2d) by means of subtraction of the individual contributions: $S_{NL} = S_{AB} - S_A - S_B$. The presence of a finite nonlinear response $S_{NL}$ provides the first conclusion of our work: the ISRS photoexcitation in the 2D spectroscopy protocol induces nonlinear optical response due to spin dynamics beyond the harmonic regime.

Henceforth, we focus our discussion on this nonlinear signal. The Fourier transform of $S_{NL}$ (Fig. 2e) reveals two features at the frequencies ($\omega_{qAFM}$, 0) and ($\omega_{qAFM}$, $\omega_{qAFM}$), conventionally labelled “pump-probe” (“PP”) and “non-rephasing” (“NR”) signals in the literature[36,37]. In typical 2D THz spectroscopy, in which collective excitations are resonantly driven by THz pulses, the PP and NR features arise from third-order nonlinearities, with a cubic dependence on the electric[38,39] or magnetic field[36,37] of the pump beam. In our scheme, by contrast, we employ optical fields and thus third-order nonlinearities do not provide contributions in the THz frequency range and are, therefore, filtered out of from $S_{NL}$ (see Supplementary Materials). The PP and NR signals in our 2D map, instead, scale cubically with the pump fluence (Fig. 2f), corresponding to a seventh-order nonlinear response $P^{\mathrm{NL}} \propto \chi^{(7)} \mathrm{E}_{\mathrm{pu}}^{6} \mathrm{E}_{\mathrm{pr}}$ controlled by anharmonic-magnons susceptibility $\chi^{(7)}$ (details in Supplementary Materials).

In Extended Data Fig. 1a we show $S_{NL}$ as a function of the pump1-probe delay (t) for several values of the pump 1-pump 2 delay (τ). The amplitude, frequency and lifetime of the magnon coherence are extracted by taking the Fourier transform of the data (Extended Data Fig. 1b). The amplitude (Extended Data Fig. 1c) of the oscillations at $\omega_{qAFM}$ of the signal exhibits a harmonic dependence on τ with period of approximately 6 ps, which corresponds to $1/\omega_{qAFM}$, giving a time representation of the NR peak. In Fig. 3a the time-trace of $S_{NL}$ displaying the longest magnon coherence time is shown together with the signal obtained with a single pump beam $S_A$, which shows the result of a canonical 1D-pump-probe experiment and thus is properly described in terms of a simple harmonic oscillator. The corresponding Fourier transforms are shown in Fig. 3b. The key observation is that the nonlinear signal $S_{NL}$ displays a coherence time longer than that of $S_A$, quantified to 30% by fitting the Fourier spectra with Eq. (**Error! Reference source not found.**) (Methods). Importantly, such a modification of the magnon oscillator properties cannot occur in a thermodynamical state. In fact, experiments demonstrate that neither an increase nor a decrease of sample temperature can simultaneously modify the linewidth of the magnon and leaving the frequency unperturbed[40], which is in actuality the behavior observed in Fig. 3a. Our results reveal a photoinduced non-equilibrium modification of the magnon dynamics, with no thermodynamical counterpart. Therefore, the key point is to identify the non-linearity responsible for the extended coherence time in the optically driven state in comparison with the harmonic excitation.

Let us first consider a phenomenological model, based on an anharmonic mechanical oscillator. In particular, we employ a Duffing oscillator subject to parametric driving, a widely studied model in mechanical systems[41], which reproduces anharmonicities resulting in modifications of the spectral line of an oscillator[41]. The equation of motion for the displacement ($x$) includes both a fourth-order anharmonic term in the potential ($V_4 \propto \beta x^4$) and a periodic modulation of the term linear in the displacement $x$:

$$m\ddot{x}(t) + 2\gamma\dot{x}(t) + \omega_0^2[1 + H(t,\tau)]x(t) + \beta x^3(t) = F(t), \tag{1}$$

where $m, \gamma, \omega_0$ and $\beta$ represent the mass, the linear viscous damping, the resonance frequency and the coefficient of third-order nonlinearity of the oscillator. The force $F(t)$ describes the impulsive driving of the oscillator, analogous to the ISRS excitation of magnons, which can equivalently be modelled as a finite initial velocity (Methods). This model provides us with the key ingredients needed to reproduce our experiment. Indeed, the anharmonic potential ($\beta x^4$) is the source of the nonlinear signal, and the increase in coherence can be reproduced by a parametric drive oscillating at the same frequency $\omega_0$ of the harmonic mode (see Extended Data Figs. 3a, 3b, 3e and 3f and methods). The results of the mechanical model are confirmed by a microscopic description of the AFM spin dynamics, based on the standard Landau-Lifshitz-Gilbert (LLG) formalism[42] that includes the light-matter interaction (see Methods). The effective field entering the LLG equation is:

$$\boldsymbol{H}_{\mathrm{eff},i} = H_{\mathrm{exch}}\, \boldsymbol{s}_j + H_{\mathrm{K2}} \boldsymbol{s}_i \cdot \boldsymbol{e}_z + H_{\mathrm{K4}}\, (\boldsymbol{s}_i \cdot \boldsymbol{e}_z)^3 + \boldsymbol{H}_{\mathrm{ext}} + \boldsymbol{H}_R(t), \tag{2}$$

where the first term represents the AFM exchange coupling contribution between the two sublattices magnetisations $\boldsymbol{s}_i$ and $\boldsymbol{s}_j$, the second and third terms describe the second and fourth-order uniaxial anisotropy contributions $H_{\mathrm{K2}}$ and $H_{K4}$, respectively. $H_{\mathrm{K2}}$ sets the magnon frequency, while $H_{K4}$ is equivalent to the anharmonic potential of the Duffing model. The static external magnetic field $\boldsymbol{H}_{\mathrm{ext}}$ is applied along *y*. It aligns the static magnetization along *y* and the Néel vector along *x*. The light-matter interaction is modelled via a Raman-like contribution to the energy $E_R(t) = -K_R I(t) \sum_i s_{ix}\, s_{iz}$, where $I(t)$ is the normalized envelope of the field intensity $E^2(t)$, with $E(t) = E_A(t) + E_B(t,\tau)$. The symbol $K_R$ represents the coupling strength, proportional to the spin-orbit coupling[43], and $s_{i\delta}$ is the $\delta$ component of the magnetization of sublattice $i$. This interaction generates an additional impulsive effective field $\boldsymbol{H}_{R,\delta}(t) = -\partial E_R/\partial s_\delta$ whose components depend on the instantaneous sublattice magnetizations, giving rise to both a direct Raman driving and a parametric contribution to the qAFM dynamics. The latter is achieved via an interplay between the two magnon modes encoded in the LLG equations, without the need of the explicit modulation of $H_{\mathrm{K2}}$ (see Methods). In Fig. 3c,d, both anisotropy coefficients are held fixed, with no externally imposed modulation of $H_{\mathrm{K2}}$.This comprehensive magnetic model reproduces the experimental results (Fig. 3c,d), even though the microscopic mechanism behind the increase of the magnon lifetime remains elusive in our numerical simulations.

To gain an analytical insight into the light-induced magnon coherence we thus derive the magnon-mediated seventh-order nonlinear response within a microscopic many-body description of the magnon modes and their coupling to light (see Methods). Let us recall that on general grounds, the harmonic non-interacting magnon mode is described by a bare propagator (Fig. 4a), corresponding to infinite-lifetime oscillations (Fig. 4b) and a delta-like spectral line (Fig. 4c). Coupling to other degrees of freedom introduces a self-energy (Fig. 4d), whose imaginary part accounts for the magnon decay and thus gives rise to a finite lifetime (Fig. 4e) and a corresponding broadening of the spectral shape (Fig. 4f). At the phenomenological level, this can be captured by introducing a damping parameter $\gamma$ in the bare magnon propagator, $D(\omega) = [\omega^2 - \omega_0^2 + 2i\gamma\omega]^{-1}$. Within a path-integral approach, the ISRS coupling between the magnon $m$ and the electric field ($E$) is introduced through a Raman-like light-matter action $S_\chi[\mathrm{m}, \mathrm{E}] \sim \chi \mathrm{E}^2 \mathrm{m}$, where $\chi$ is a third-order tensor scaling as the $K_R$ coupling introduced in the spin model above[43]. Integrating out the matter field $m$ yields the third-order nonlinear optical polarization,

$$P^{(3)}(\omega_t) \propto \chi^2 D(\omega_t), \tag{3}$$

where $\omega_t$ is the frequency associated with the pump-probe delay $t$ and we drop here and in what follows the explicit dependence of the polarization on the electric fields. The response thus follows the magnon propagator, and it is therefore peaked at $\omega_0$, with a coherence time set by $\frac{1}{\gamma}$, as observed in conventional one-dimensional ISRS pump-probe. We extend the action by introducing a quartic anharmonic interaction $S_{\mathrm{anh}}[\mathrm{m}] \sim g\mathrm{m}^4$, mediated by a phenomenological constant $g$, and the quadratic excitation $S_\Delta[\mathrm{m}, \mathrm{E}] \sim \Delta \mathrm{E}^2 \mathrm{m}^2$, mediated by $\mathit{\Delta}$. The latter term represents a light-induced parametric modulation of the magnon frequency, inspired by the Duffing model.

The magnon-mediated nonlinear response can be expressed in a perturbative diagrammatic expansion. We consider the seventh-order nonlinear polarization, consistent with the experimentally detected cubic fluence dependence (Fig. 2f). Among the possible seventh-order contributions, we consider the simplest diagram that contains all the key interaction terms identified above: a tadpole-like, light-induced self-energy correction to the bare magnon propagator (Extended data Fig. 7). The 2D map evaluated with this diagrammatic approach[44–46] (Extended data Fig. 8) reproduces the experimental signal $S_{NL}$. We calculate the 2D nonlinear polarization associated with this process, setting $\tau = 0$ to compare the result with $\tau = 5.5$ ps, being separated by a $\tau$-period of the qAFM mode oscillation. The nonlinear polarization reads (Supplementary Material)

$$P^{(7)}(\omega_t, \tau = 0) \propto \chi^2 g \Delta^2 D(\omega_t)(D * \Pi)(\omega_t), \tag{4}$$

where $*$ denotes the convolution, and $\mathit{\Pi}$ represents the self-energy contribution arising from light-induced magnon. Because the convolution $(D * \Pi)(\omega_t)$ has a linewidth comparable to that of the bare magnon propagator, the resulting nonlinear polarization contains the product of two spectrally overlapping response functions, $D(\omega_t)(D * \Pi)(\omega_t)$. This product suppresses contributions away from their common resonance, yielding a narrower spectral response than that predicted by Eq. (3). The observed suppression of magnon decoherence is thus reproduced in both the time (Fig. 3e) and frequency (Fig. 3f) domains. These results show that a light-induced self-energy (Fig. 4g) can enhance the coherence time of collective excitations (Fig. 4h), thereby narrowing their spectral linewidth (Fig. 4i). Importantly, the diagrammatic approach enables us to rule out another possible microscopic cause of magnon nonlinearities, namely magnon-magnon scattering. Our treatment (see Supplementary information) demonstrates that magnon-magnon interaction is fundamental to activate a the seventh-order nonlinear signal but cannot alone modify the magnon bandwidth. We stress that the microscopic spin model and the perturbative diagrammatic calculations developed here are consistent, as demonstrated in the Methods.

Our results demonstrate that, contrary to the common wisdom established in the literature, the optical excitation is not necessarily detrimental for the coherence time of photodriven collective excitations. By experimentally combining non-resonant ISRS with 2D spectroscopy, we find that the coherence time of anharmonic magnon dynamics exceeds the conventional value observed in the harmonic regime of spin dynamics. The light-induced extension of coherence time takes place at room temperature. The phenomenological Duffing model, microscopic two-sublattice spin dynamics simulations and a microscopic many-body description identify two necessary elements for the optical suppression of magnon decoherence: light-spin coupling quadratic in the magnetic coordinate and anharmonic fourth order contribution to the anisotropy. These elements are common in antiferromagnets[47] and altermagnets, which cover by far most of the magnetically ordered systems in nature. Therefore, our results lay the foundations to increase the coherence time in a wide variety of materials, establishing a route to stabilise coherent collective dynamics, functionally for magnon-based quantum technologies.

## Acknowledgements

This work was supported by the Deutsche Forschungsgemeinschaft (DFG) through the program BO 5074/1−1 and the grant 425217212 (SFB1432, infrastructure and equipment). The authors thank Stephan Eggert and Christian Beschle for technical support. This work was supported by the collaborative network COST Action “CHIROMAG” (CA 23136). The work of A.M., M.C. and G.F. was supported by Project No. PRIN 2020LWPKH7 funded by the Italian Ministry of University and the Petaspin Association (https://www.petaspin.com). L.B. and N. S. acknowledge the European Union under the project MORE-TEM ERC-SYN (Grant No. 951215); Sapienza University under the project Ateneo (Grants No. RM123188E357C540, No. RP124190A63FAA97 and No. RM125199BD4DE0C4); and by the Italian Ministry of Education, University and Research under Project PRIN2022-CoInEx (Grant No. 2022WS9MS4).

## Methods

### Sample growth and characterization

A commercially purchased single crystal oriented along the [001] axis was polished to a thickness of 35 µm for our experiments. The absorption spectrum in Fig. 1c was measured using a stabilized tungsten halogen light source (spectra ranging from 360 - 2600 nm) and two USB-spectrometers to cover the entire VIS/NIR range. The optical spectra were then combined into a single plot displaying a broad spectral range (Fig. 1b).

## Laser system and magneto-optical pump-probe experiment

Time-resolved magneto-optical measurements with femtosecond temporal resolution were performed using a commercial Yb:KGW laser system operating at a central wavelength of 1026 nm and a repetition rate of 50 kHz. Pump pulses centred at 1350 nm (0.92 eV) were generated by a commercial two-stage noncollinear optical parametric amplifier and had a pulse duration of 50 fs. Probe pulses with a central wavelength of 1200 nm (1.03 eV) and a duration of 115 fs were produced in a home-built single-stage noncollinear optical parametric amplifier.

The pump beam was divided by a 50:50 beam splitter (Thorlabs BSW12R) into two arms in which light propagates along identical excitation paths. One pump arm was temporally delayed using a nanopositioning stage (attocube systems ECSx3030). Each pump beam was modulated by an optical chopper to enable independent pulse discrimination (see Extended Data Fig. 4). The two pump beams were subsequently recombined using a second 50:50 beam splitter of the same type and directed onto the sample.

The differential signal contributions are obtained by subtracting the background $S_{00}$ from the respective induced signal components:

$$
\begin{gathered}
S_A = S_1 - S_{00}, \\
S_B = S_2 - S_{00}, \\
S_{AB} = S_{12} - S_{00}.
\end{gathered}
\tag{M1}
$$

The signal $S_{AB}$ contains nonlinear contributions that cannot be described as a simple superposition of the individual signals ($S_A + S_B$). The nonlinear signal is defined as

$$
S_{NL} \equiv S_{AB} - S_A - S_B. \tag{M2}
$$

The probe beam was incident on the sample at an approximately perpendicular angle and focused to a $1/e^2$ spot size of 19 × 20 $\mu m^2$. The pump pulses impinged on the sample at a noncollinear angle of approximately 12°. The focal diameters ($1/e^2$) of the excitation beams were 34 × 37 $\mu m^2$ for the not-delayed pump and 33 × 34 $\mu m^2$ for the delayed pump beam. All beam sizes were measured using a commercial beam profiler together with its integrated software.

Ultrafast spin dynamics was detected by monitoring pump-induced changes in the ellipticity of the transmitted probe polarization using a balanced detection scheme consisting of a quarter-wave plate, a half-wave plate, a Wollaston prism, and a pair of photodiodes (Thorlabs PDB450C). In the present experimental geometry, the detected ellipticity arises from the magneto-optical Cotton–Mouton effect[31] .

## Data analysis

**Fitting procedure in the time-domain.** The pump-probe data were fitted using a function comprising the sum of two exponentially damped sinusoidal terms, as well as an exponential decay term, namely

$$f(t) = \sum_{i=1}^{2} a_i \sin(2\pi \mathrm{f}_i t + \phi_i)\, e^{-t/\tau_i} + b_{bk} e^{-t/\tau_{bk}} + c, \tag{M3}$$

where $a_i$, $f_i$, $\phi_i$, and $\tau_i$ refer to the amplitude, frequency, phase, and relaxation time of the qFM- and qAFM-modes, respectively. The last two terms describe the background on top of which the oscillations are superimposed.

**Processing and fitting of the 2D spectroscopy signals.** For better visualization of the 2D maps in Fig. 2 A-D, a third-degree polynomial background was subtracted from the individual signals along delay $t$ per time delay $\tau$. In Fig. 2 B-D, only the areas after the second excitation pulse ($t > \tau$) have been corrected.

Since the signal before the arrival of the first or second excitation beam does not carry any physical information in the nonlinear signal $S_{\mathrm{NL}}$, this range is removed using a Tukey window function (triangular region Fig. 3d). This window also suppresses the immediate post-excitation delay range (~ 15 ps) in order to reduce contributions from reflections in the beam splitter of the experimental setup. This is followed by a fast 2D Fourier transform with 2x zero padding to generate the signal $|\tilde{S}_{\mathrm{NL}}|$. We perform a two-dimensional curve fitting of the NR and PP signatures with an equation corresponding to a two-dimensional Lorentzian function, which is

$$P(f_{\mathrm{det}}, f_{\mathrm{ex}}) = \frac{A}{1+\left((f_{det}-f_1)/\sigma_1\right)^2+\left((f_{ex}-f_2)/\sigma_2\right)^2} + B, \tag{M4}$$

where $A$ describes the amplitude, $f_1$ and $f_2$ describe the central frequencies along the $f_{\mathrm{det}}$ and $f_{\mathrm{ex}}$ axes, respectively, with corresponding standard deviations $\sigma_1$ and $\sigma_2$, and $B$ describes the background.

For the Lorentz-fits of the Fourier-transformed signals of the data in Extended Data Figure 1 the following function was used:

$$L(f) = \frac{A}{1 + [\tau_{\mathrm{LT}}(f - f_0)]^2} + C, \tag{M5}$$

where $A$ describes the amplitude, $\tau_{\mathrm{LT}}$ the lifetime, $f_0$ the center frequency and $C$ an offset. The FFT was computed by first isolating the time domain signals with a Tukey window to eliminate the signals at the overlap. All error bars indicate one standard uncertainty of the fitted parameters.

**Duffing equation of motion in 2D-spectroscpy scheme.** To qualitatively capture the nonlinear response, we employ an empirical model in the form of an anharmonic oscillator, following Refs.[36,41] In the following, we restrict the discussion to those results of the model that are relevant for the subsequent analysis. The purpose of this empirical approach is to provide an intuitive, qualitative connection to the equation of motion of the magnetic system described in Ref.[48]. The Duffing equation of motion can be written as

$$\ddot{x}(t) + 2\gamma\dot{x}(t) + \omega_0^2 x(t) + \beta x^3(t) = 0 \tag{M6}$$

Here, $\gamma$ denotes the damping constant and $\omega_0$ the resonance frequency of the unperturbed oscillator and $\beta$ the anharmonic coefficient inducing the nonlinearity. Because only the qAFM mode exhibits a nonlinear response in the experiment, it is sufficient to model this mode. The excitation by ISRS is implemented via the initial condition $X = (0, v_0)$. The initial values for the combined signal contributions (both excitation impulses acting on the oscillator) at the time $\tau$ of the second pulse are constructed from the instantaneous positions $x(\tau)$ and velocities of the oscillators, where the driving impulse values $v(\tau)$ are added to the initial condition, $X = (x(\tau), v(\tau) + v_0)$. The time integration is performed with a time step $\Delta t = 5 \cdot 10^{-5}\,"ns"$ over the intervals $\tau = [0{,}0.5]\,"ns"$ and $t = [0{,}1]\,"ns"$ using the adaptive Runge-Kutta method from MATLAB (ode45).

Simulating the signals within the framework of two-dimensional spectroscopy yields the nonlinear signal map shown in Extended Data Fig. 3a and its Fourier transform in Extended Data Fig. 3b. A comparison of the simulated data with the experimental results presented in Fig. 3d,e demonstrates good agreement. For a time delay of $\tau = 5.5ps$, the signals $S_A$ and $S_{NL}$ are shown in Extended Data Fig. 3c and their Fourier transforms in Fig. 3d, revealing no change in the lifetime.

Since the second pump pulse interacts with a system that is already excited, this effect must be incorporated into the equation of motion. To this end, an anisotropy-induced restoring term is introduced by substituting $\omega_0^2 \rightarrow \omega_0^2[1 + H_{\text{mod}} \cos(\omega_{\text{P}} t)]$, where $\omega_{\text{P}} = \omega_0$. We note that this term is equivalent to a parametric drive of the Duffing oscillator. Neglecting the modulation in the nonlinear term, the resulting equation of motion becomes

$$\ddot{x}(t) + 2\gamma\dot{x}(t) + \omega_0^2[1 + H_{\text{mod}} \cos(\omega_{\text{P}} t)]x(t) + \beta x^3(t) = 0 \tag{M7}$$

The $S_A$ and $S_{NL}$ signals for $\tau = 5.5ps$, together with their Fourier transforms, are presented in Extended Data Fig. 3e,f. In the Fourier domain, a difference in the lifetime of the qAFM mode becomes apparent without introducing a modulation in the lifetime parameter $\gamma$.

## Magnetic model

To interpret the nonlinear response, we model hematite as a two-sublattice AFM, each sublattice being characterized by two magnetization vectors $\boldsymbol{s}_1 = \boldsymbol{M}_1/M_s$ and $\boldsymbol{s}_2 = \boldsymbol{M}_2/M_s$ ($|\boldsymbol{s}_i| = 1$). The sublattices evolve according to the following coupled Landau–Lifshitz–Gilbert (LLG) equations:

$$\begin{cases} \dfrac{\partial \boldsymbol{s}_1}{\partial t} = -\dfrac{\mu_0 \gamma_e}{(1 + \alpha_G^2)} \left[ (\boldsymbol{s}_1 \times \boldsymbol{H}_{\text{eff},1}) + \alpha_G \boldsymbol{s}_1 \times (\boldsymbol{s}_1 \times \boldsymbol{H}_{\text{eff},1}) \right] \\ \dfrac{\partial \boldsymbol{s}_2}{\partial t} = -\dfrac{\mu_0 \gamma_e}{(1 + \alpha_G^2)} \left[ (\boldsymbol{s}_2 \times \boldsymbol{H}_{\text{eff},2}) + \alpha_G \boldsymbol{s}_2 \times (\boldsymbol{s}_2 \times \boldsymbol{H}_{\text{eff},2}) \right] \end{cases}, \tag{M8}$$

where $\gamma_e$ is the gyromagnetic ratio, $\mu_0$ is the vacuum permeability and $\alpha_G$ is the Gilbert damping. $\boldsymbol{H}_{\text{eff,i}} = -(1/M_s)\, \partial E / \partial \boldsymbol{s}_i$ is the effective field obtained from the magnetic internal energy:

$$E = -\sum_{i<j} J_{\text{ex}} \boldsymbol{s}_i \cdot \boldsymbol{s}_j - \sum_i K_{U2} (\boldsymbol{s}_i \cdot \boldsymbol{e}_z)^2 - \sum_i K_{U4} (\boldsymbol{s}_i \cdot \boldsymbol{e}_z)^4 - \mu_0 \sum_i \boldsymbol{s}_i \cdot \boldsymbol{H}_{\text{ext}} + E_R(t). \tag{M9}$$

$J_{\text{ex}}$ describes antiferromagnetic exchange, $K_{U2}$ and $K_{U4}$ are the second- and fourth-order anisotropy coefficients with easy-axis $\boldsymbol{e}_z$. The static magnetic field is $\mu_0 \boldsymbol{H}_{\text{ext}} = 0.25 \boldsymbol{e}_y$ T and the Raman interaction is $E_R(t) = -K_R I(t) \sum_i s_{ix} s_{iz}$, giving the effective field $\boldsymbol{H}_{Ri}(t) = \frac{\mu_0 K_R I(t)}{M_s} (s_{iz}\, \boldsymbol{e}_x + s_{ix} \boldsymbol{e}_z)$. The chosen form for the Raman interaction is the canonical expression of the inverse Cotton-Mouton effect[33,34]. It contains two magnetic components, one parallel and one orthogonal to the easy-axis. Since the hard-axis of the anisotropy is along the z-axis ($K_{U2}$ and $K_{U4}$ negative), the qAFM is determined by fluctuations of the out-of-plane component of the Néel vector, $L_z = (s_{1z} - s_{2z})/2$. This transient component displays anharmonic dynamics induced by the fourth-order anisotropy $K_{U4}$. The effective field $\boldsymbol{H}_{Ri}$ induces a torque on both the z and y components of the spin fluctuations $\boldsymbol{s_i}$. To identify its effect on the qAFM mode the LLG equations should be rewritten in terms of the variables $m_{z,y} = s_{1z,y} + s_{2z,y}$ and $L_{z,y} = s_{1z,y} - s_{2z,y}$ which describe the fluctuations of the ferromagnetic and Néel vectors, respectively. One can then see that $\boldsymbol{H}_{Ri}$ induces a standard Raman driving of the qAFM model, while it induces a parametric-like modulation on the qFM mode, thanks to a torque proportional to $K_R I(t) h s_{iz}$, where $h \equiv s_{1y}^{eq} = s_{1y}^{eq}$ is the equilibrium ferromagnetic component along y induced by $\boldsymbol{H}_{\text{ext}}$. $K_R = 1 \times 10^{-26}$ J represents the coupling strength, while the intensity $I(t) = I_A(t_A) + I_B(t_B)$ is the sum of two Gaussian pulses $I_j(t) = \exp\left[-4\frac{\ln 2 (t-t_j)^2}{\Delta t^2}\right]$, where $\Delta t = 75$ fs is the intensity full width at half maximum and $\tau$ is the delay between the pumps, so that $t_A = 0\ s$ and $t_B = \tau$. Here $I(t)$ represents the envelope of $E^2(t)$, that is the only part relevant to excite a magnon mode via a difference-frequency Raman process. The magnetic parameters are the following: AFM exchange coupling constant $A_{\text{ex}} = J_{\text{ex}}/a_0 = -1 \times 10^{-10}$ J/m with atomistic exchange coupling $J_{\text{ex}} = -5 \times 10^{-20}$ J and lattice constant $a_0 = 0.5$ nm, second-order uniaxial anisotropy constant $K_{U2} = -2.4 \times 10^3$ $J/m^3$ and fourth-order uniaxial anisotropy constant $K_{U4} = -1.2 \times 10^3$ $J/m^3$ (negative values favours the plane normal to $z$), saturation magnetisation $M_S = 3.19 \times 10^5$ A/m and Gilbert damping $\alpha_G = 5 \times 10^{-5}$. We first relax the spins under the static field using $\alpha_G = 2$ giving a Néel vector approximately along $\boldsymbol{e}_{\text{x}}$ with a small canting along $\boldsymbol{e}_y$. Separate simulations with pump A, pump B and both pumps give signals $S_A$, $S_B$ and $S_{AB}$. The nonlinear signal is obtained as $S_{\text{NL}} = S_{AB} - S_A - S_B$. Integration is performed with a Heun integration scheme with a 10 fs time-step.

## Microscopic diagrammatic model

For a microscopic picture of the 2DCS we employ a perturbative effective-action approach in Matsubara space. Within this framework, the qAFM magnon field $m$ represents the fluctuations of the magnetic order parameter, while its coupling to electromagnetic perturbations is introduced through higher orders interaction terms in the action. The total action reads

$$S[\text{m}, \text{E}] = S_0[\text{m}] + S_{\text{anh}}[\text{m}] + S_\chi[\text{m}, \text{E}] + S_\Delta[\text{m}, \text{E}]. \tag{$M10$}$$

Here,

$$S_0[\text{m}] = -\sum_{i\Omega_m} (\Omega_m^2 + \omega_0^2)|\text{m}(i\Omega_m)|^2 = \sum_{i\Omega_m} D^{-1}(i\Omega_m)|m(i\Omega_m)|^2 \tag{$M11$}$$

describes the non-interacting magnon field;

$$S_{\text{anh}}[\text{m}] = \sum_{i\Omega_m}\sum_{i\Omega_n}\sum_{i\Omega_l}\sum_{i\Omega_s} g\, \text{m}(i\Omega_m)\text{m}(i\Omega_n)\text{m}(i\Omega_l)\text{m}(i\Omega_s)\delta_{i\Omega_s, -i\Omega_m - i\Omega_n - i\Omega_l} \tag{$M12$}$$

encodes the four-magnon anharmonicity mediated by $g$;

$$S_\chi[\text{m}, \text{E}] = \sum_{i\Omega_m}\sum_{i\Omega_n}\sum_{i\Omega_l} \chi\, \text{E}(i\Omega_m)\text{E}(i\Omega_n)\text{m}(i\Omega_l)\delta_{i\Omega_l, -i\Omega_m - i\Omega_n} \tag{$M13$}$$

is a Raman-like excitation mediated by $\chi$;

$$S_{\Delta}[\mathrm{m},\mathrm{E}] = \sum_{i\Omega_m}\sum_{i\Omega_n}\sum_{i\Omega_l}\sum_{\mathrm{i}\Omega_{\mathrm{s}}} \Delta\, \mathrm{E}(i\Omega_m)\mathrm{E}(i\Omega_n)\mathrm{m}(i\Omega_l)\mathrm{m}(i\Omega_s)\delta_{i\Omega_s,-i\Omega_m-i\Omega_n-i\Omega_l} \qquad (M14)$$

describes a two-magnon excitation mediated by $\Delta$; $\Omega_m$ are bosonic Matsubara frequencies, and the Kronecker deltas ensure energy conservation.

Within this formalism, the nonlinear optical response is obtained by integration of the matter degrees of freedom $m$. The simplest seventh-order process that contains all the interactions described above is a light-induced tadpole-like correction of the magnon self-energy, described by the effective action

$$S_{\mathrm{eff}}[\mathrm{E}] = \sum_{i\Omega_m}\sum_{i\Omega_n}\sum_{i\Omega'_m}\sum_{i\Omega'_n}\sum_{i\Omega''_m}\sum_{i\Omega''_n}\sum_{i\Omega'''_m}\sum_{i\Omega'''_n} \chi^2 g \Delta^2 [D(i\Omega_{mn})D(i\Omega'''_{mn})\Pi(i\Omega'_{mn}, i\Omega''_{mn})]$$

$$\times\, E(i\Omega_m)E(i\Omega_n)E(i\Omega'_m)E(i\Omega'_n)E(i\Omega''_m)E(i\Omega''_n)E(i\Omega'''_m)E(i\Omega'''_n)\delta_{i\Omega'''_{mn},-i\Omega_{mn}-i\Omega'_{mn}-i\Omega''_{mn}}, \quad (M15)$$

where $i\Omega_{mn} = i\Omega_m + i\Omega_n$, and

$$\Pi(i\Omega'_{mn}, i\Omega''_{mn}) = \sum_{i\omega_n} D(i\omega_n)D(i\omega_n + i\Omega'_{mn})D(i\omega_n + i\Omega'_{mn} + i\Omega''_{mn}) \qquad (M16)$$

represents the magnon tadpole. The seventh-order polarization is then found as the functional derivative of the effective action $P(\omega) \propto \frac{\delta S_{\mathrm{eff}}[\mathrm{E}]}{\delta \mathrm{E}(-\omega)}$ after analytic continuation of all Matsubara frequencies $i\Omega_m \rightarrow \omega + i0^+$.

Finally, the time delays are introduced in the total electric field as $\mathrm{E}(\omega) \rightarrow \mathrm{E}(\omega, t, \tau) = \mathrm{E}_A(\omega)e^{-i\omega t} + \mathrm{E}_B(\omega)e^{-i\omega(t-\tau)} + \mathrm{E}_{\mathrm{pr}}(\omega)$. The 2D maps reported in Extended Data Figure 8 are obtained after Fourier transform of the nonlinear polarization.

## Comparison between the three theoretical formalisms

The Duffing oscillator provides a phenomenological description of the spin fluctuations in terms of an effective mechanical variable $x$, quadratically coupled to the electric field, with the optical excitation entering as a parametric modulation of the spring constant. The solution of the corresponding equation of motion accounts for contributions at all orders in the perturbation, successfully reproducing the observed increase in the magnon lifetime. This phenomenological approach thus captures the essential features of the experimental observations and provides insight into the ingredients required for a microscopic theoretical description.

The LLG model describes these fluctuations in terms of the two sublattice spins. In this description, the out-of-plane Néel vector fluctuation $L_z$ corresponds to the effective mechanical variable $x$. In this model, the second- and fourth-order magnetic anisotropies contribute to the harmonic and anharmonic terms of the effective potential, respectively. The optical excitation through the Raman energy $E_R(t) = -K_R I(t) \sum_i s_{ix} s_{iz}$ provides both the ISRS driving of the $L_z$ mode and a parametric modulation of the magnon energy, achieved through the exchange of $L_y$ fluctuations. Indeed, the non-linear character of the LLG equations makes the fluctuations of the two transverse modes intrinsically intertwined via the constraint on the modulus and the presence of anharmonic terms.

The microscopic diagrammatic approach formally establishes the physical connection between the effective mechanical fluctuations $x$ of the Duffing model and the magnon field $m$. Within this framework, the parametric modulation of the spring constant acquires a microscopic interpretation in terms of a light-induced self-energy correction arising from two-photon two-magnon scattering processes. This correction modifies the magnon dynamics through a fourth-order anharmonic interaction, which provides the microscopic counterpart of the nonlinear potential $ax^4$ in the mechanical model. Furthermore, the perturbative nature of the diagrammatic approach allows us to isolate the seventh-order response and identify the specific microscopic scattering processes responsible for the enhancement of the magnon coherence time.

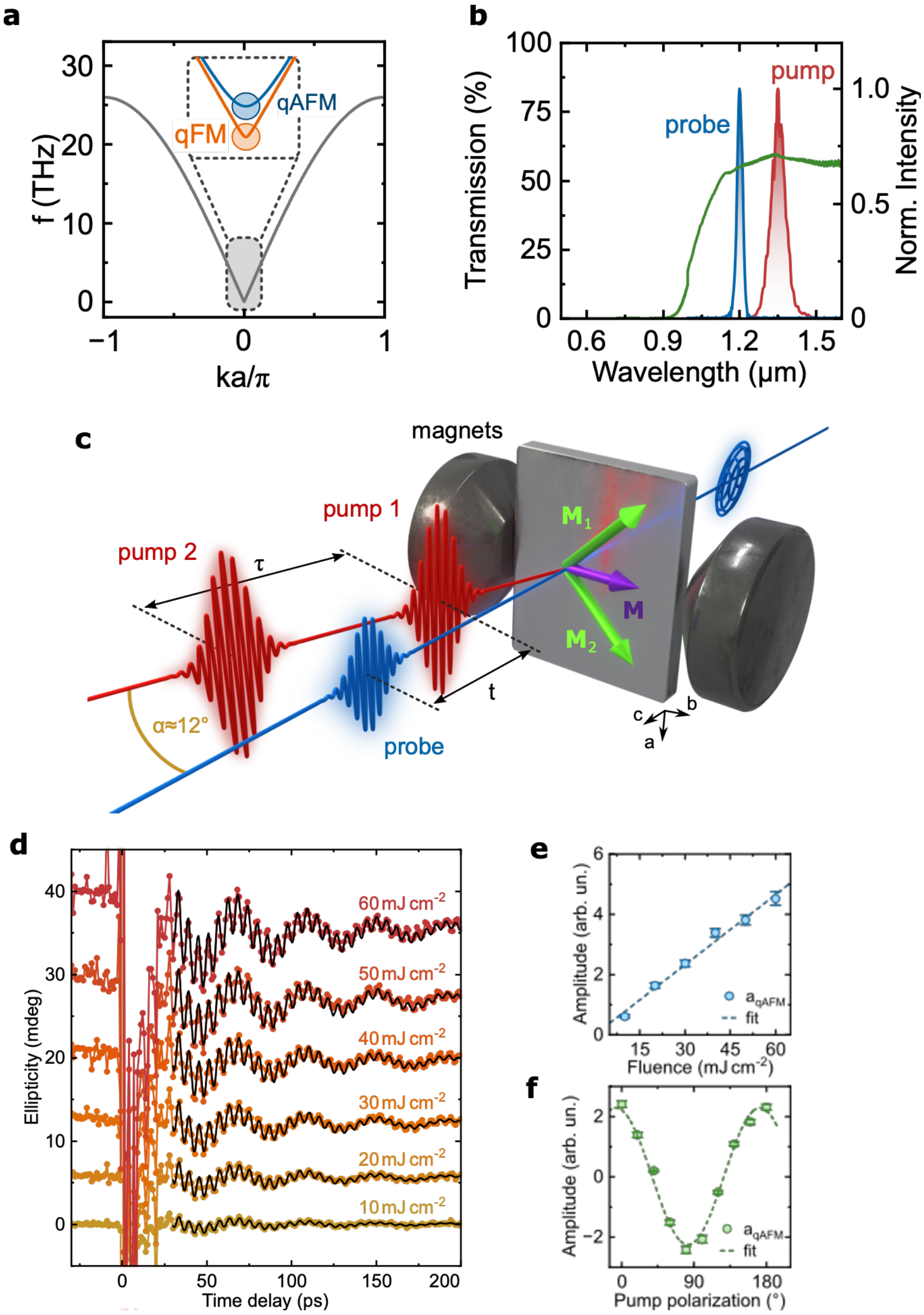

**Figure 1. Sample and experimental setup. a**. Magnon dispersion relation of hematite. The inset zooms on the centre of the Brillouin zone. The two resonance modes (k=0) are called quasi-ferromagnetic (qFM) and quasi-antiferromagnetic (qAFM) modes. **b.** Transmissivity of the sample. The intensities of the optical spectra of the pump (red) and probe (blue) pulses used in the pump-probe-experiments are shown on the right y-axis. **c.** Sketch of the experimental setup. Two identical beams (pump 1 and pump 2) with central wavelength 1350 nm (0.92 eV, 50 fs), delayed relatively to each other by τ, excite the sample. Time-delayed probe pulses with central wavelength 1200 nm (1.03 eV, 110 fs) monitor the transient spin dynamics. The ellipticity change of the probe beam induced by magneto-optical effects is detected using the balanced detection scheme. The probe beam impinges nearly normal to the sample surface (parallel to the crystallographic c-axis), while the pump beams hits at an angle of ≈12°. An external magnetic field of $\mu_0 H_{\text{ext}}$ = 250 mT is applied parallel to the sample surface, saturating the finite magnetization M in the crystallographic ab-plane. **d.** Time-resolved measurements with only one excitation beam (pump 1) for different values of the pump fluence. The measurements and the corresponding fitting curves (black lines, Equation (**Error! Reference source not found.**)) are vertically offset for clarity. The pump beam polarization is $\phi = 80°$, and the probe beam is p-polarized ($\phi_{pr} = 0°$), where $\phi$ represents the angle between the *b* and *a* axes in panel c. **e.** Extracted amplitude of the oscillations of the qAFM mode. The dependence of the amplitude on the fluence is consistent with the ISRS linear trend[27,29]. **f.** Extracted oscillations amplitude induced by different pump polarization states. The dashed line corresponds to a fit using $sin(2\phi + \phi_0)$, consistent with the symmetry of ISRS in hematite[10] .

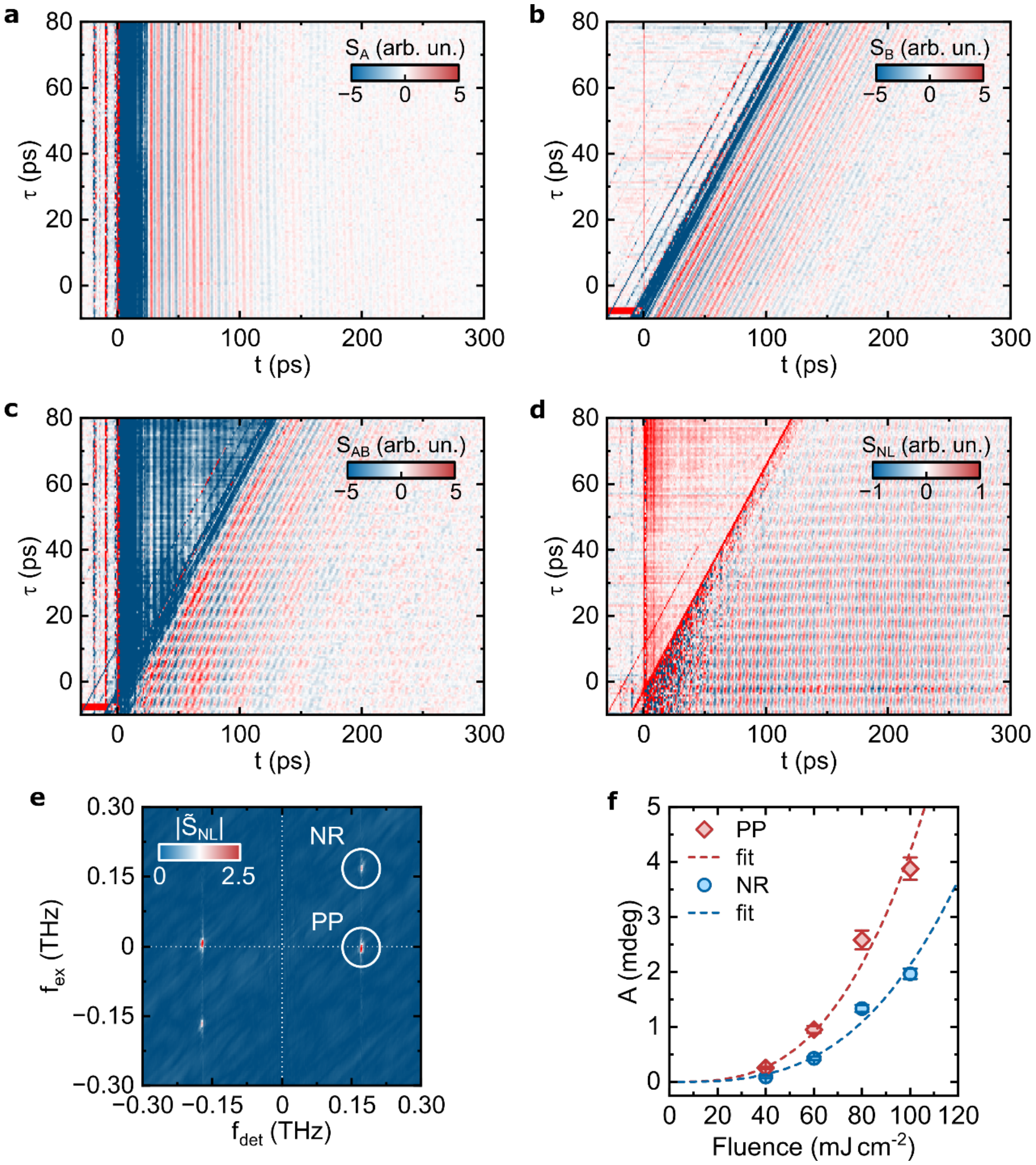

**Figure 2. Non-resonant magneto-optical two-dimensional spectroscopy. a-d** Two-dimensional ellipticity of the probe polarization $S_I$ ($I = A, B, AB, NL$) as a function of the delays t and $\tau$ (data processing described in Methods). The pump pulse polarizations are $\left(\phi_{"p1"}, \phi_{"p2"}\right) = (80°, 80°)$ with pump fluences $F_{p1} = F_{p2} = 50$ $mJ/cm^2$. The probe polarization is $\phi_{pr} = 40°$. **e** Fourier transform of the nonlinear signal $|\tilde{S}_{NL}|$. The non-rephasing (NR) and pump-probe (PP) signatures appear exclusively for the qAFM mode. **f** Amplitudes of the signatures from panel **e** for different total fluences using a two-dimensional Lorentz profile (Eq. (**Error! Reference source not found.**), see Methods) as fitting function. The dashed lines are fits using a cubic function of the form $f(x) = ax^3$ for the PP and NR amplitudes.

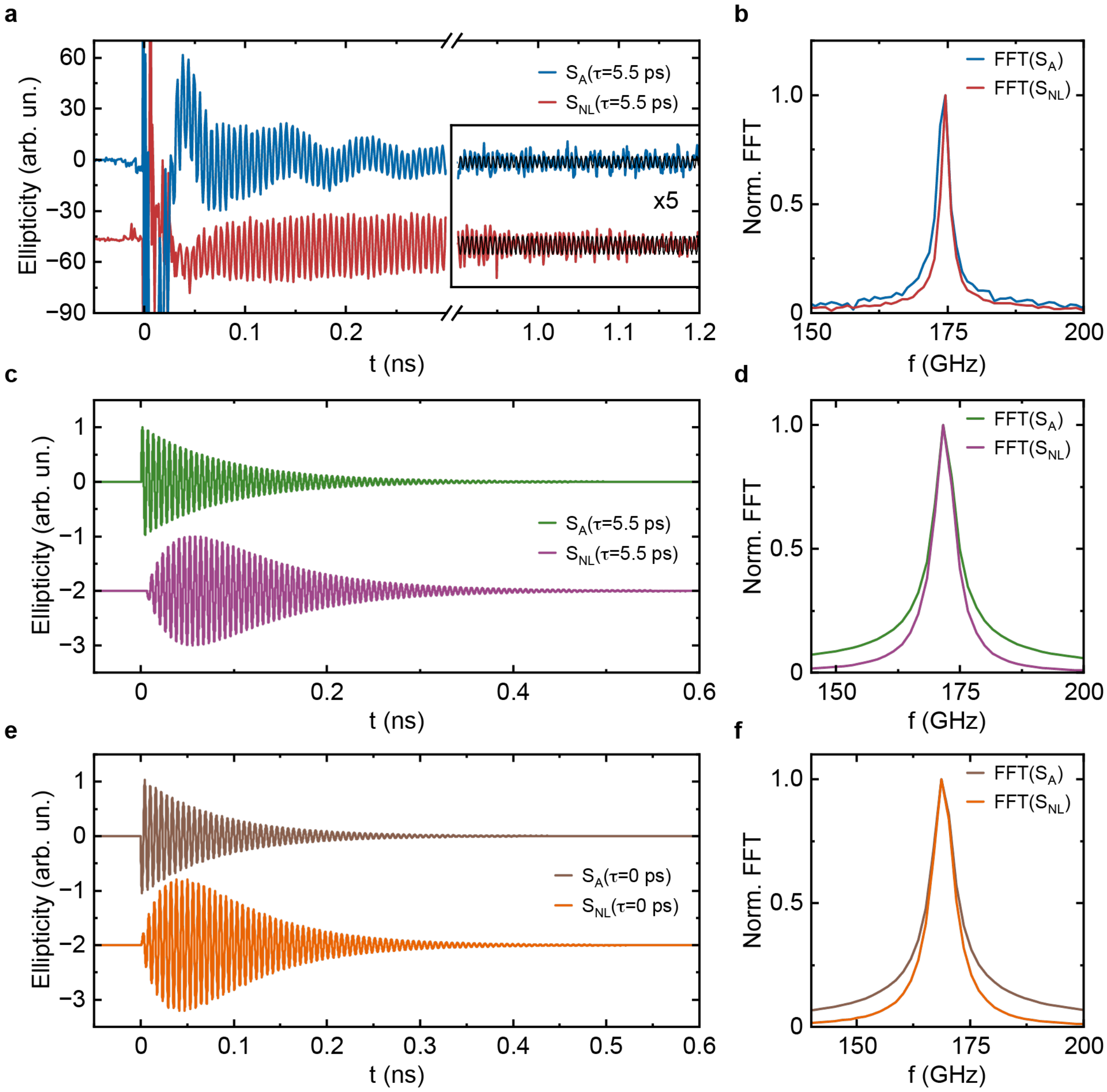

**Figure 3. Coherence time change of the nonlinear magnons. a** Comparison of the extracted single-pulse signal $S_A$ and nonlinear signal $S_{NL}$ for $\tau = 5.5ps$. **b** Fourier-transform of the data presented in **a**. **c.** Comparison of the extracted single-pulse signal $S_A$ and nonlinear signal $S_{NL}$ of the microscopic two-sublattice spin dynamics simulation for $\tau = 5.5ps$ and **d** the corresponding Fourier transform. **e.** Comparison of the calculated single-pulse signal $S_A$ and nonlinear signal $S_{NL}$ with the microscopic many-body diagrammatic approach for $\tau = 0ps$ and **f** the corresponding Fourier transform.

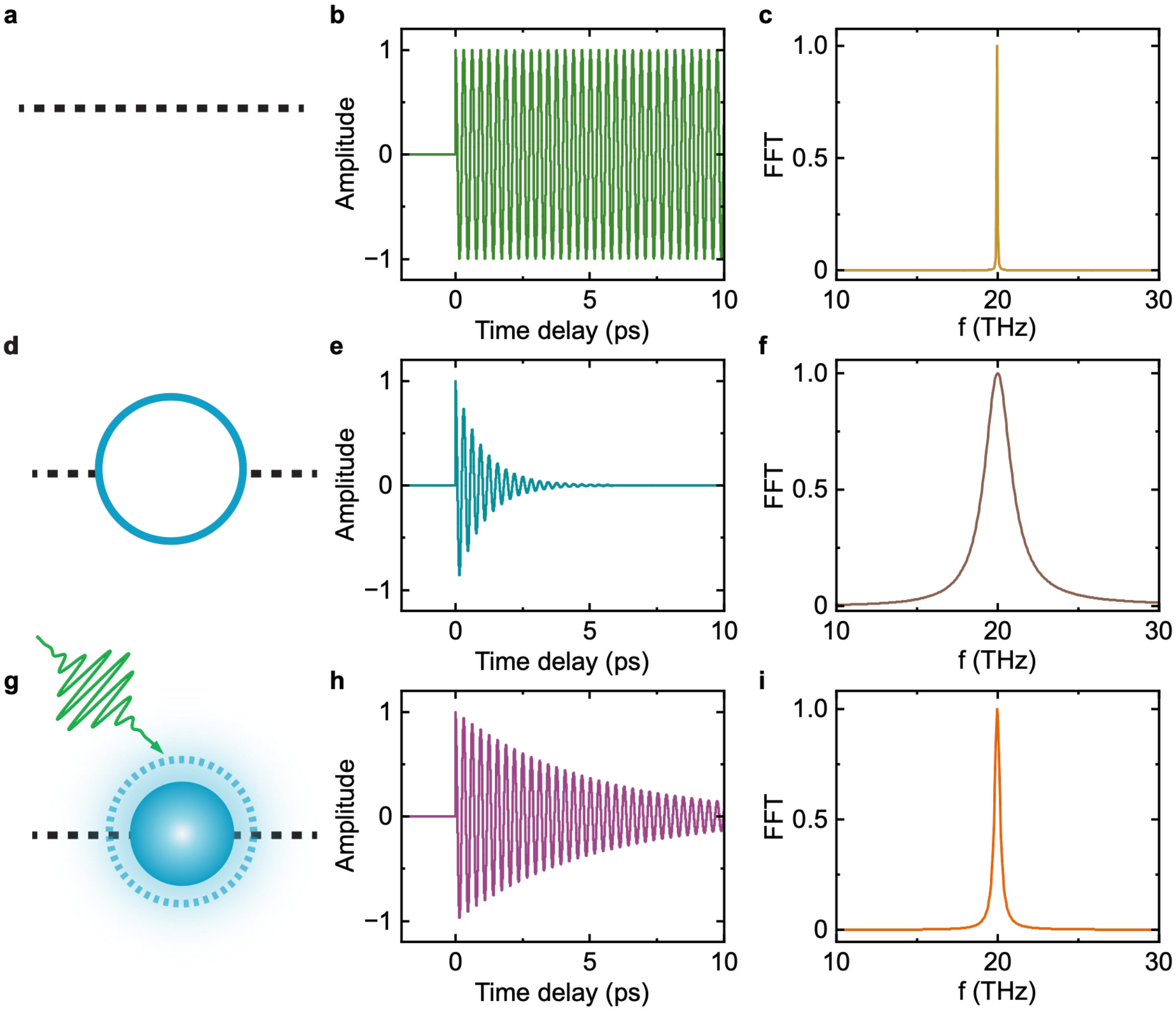

**Figure 4. Light-induced modification of the magnon self-energy.** **a.** Diagrammatic representation of a freely propagating magnon. **b.** Time-domain amplitude oscillation of a magnon mode impulsively activated at time delay 0 ps and **c** the corresponding spectrum obtained via Fourier transform. **d.** Diagrammatic representation of a propagating magnon interacting with the environment. The interactions are represented by the self-energy and are phenomenologically expressed by means of the damping parameter $\gamma$. **e**. Effect of the interaction in the time-domain: The oscillation is damped and acquires a finite lifetime. **f**. Effect of the interaction in the frequency-domain: the linewidth is broader than in panel c. **g**. Light-induced modification of the self-energy. **h**. Effect of the light-induced modification of the self-energy in the time-domain: The oscillation is less damped than in panel e, and the lifetime is increased. **i**. Effect of the light-induced modification of the self-energy in the frequency-domain: The bandwidth is narrower in comparison with panel f.

# Extended Data Figures

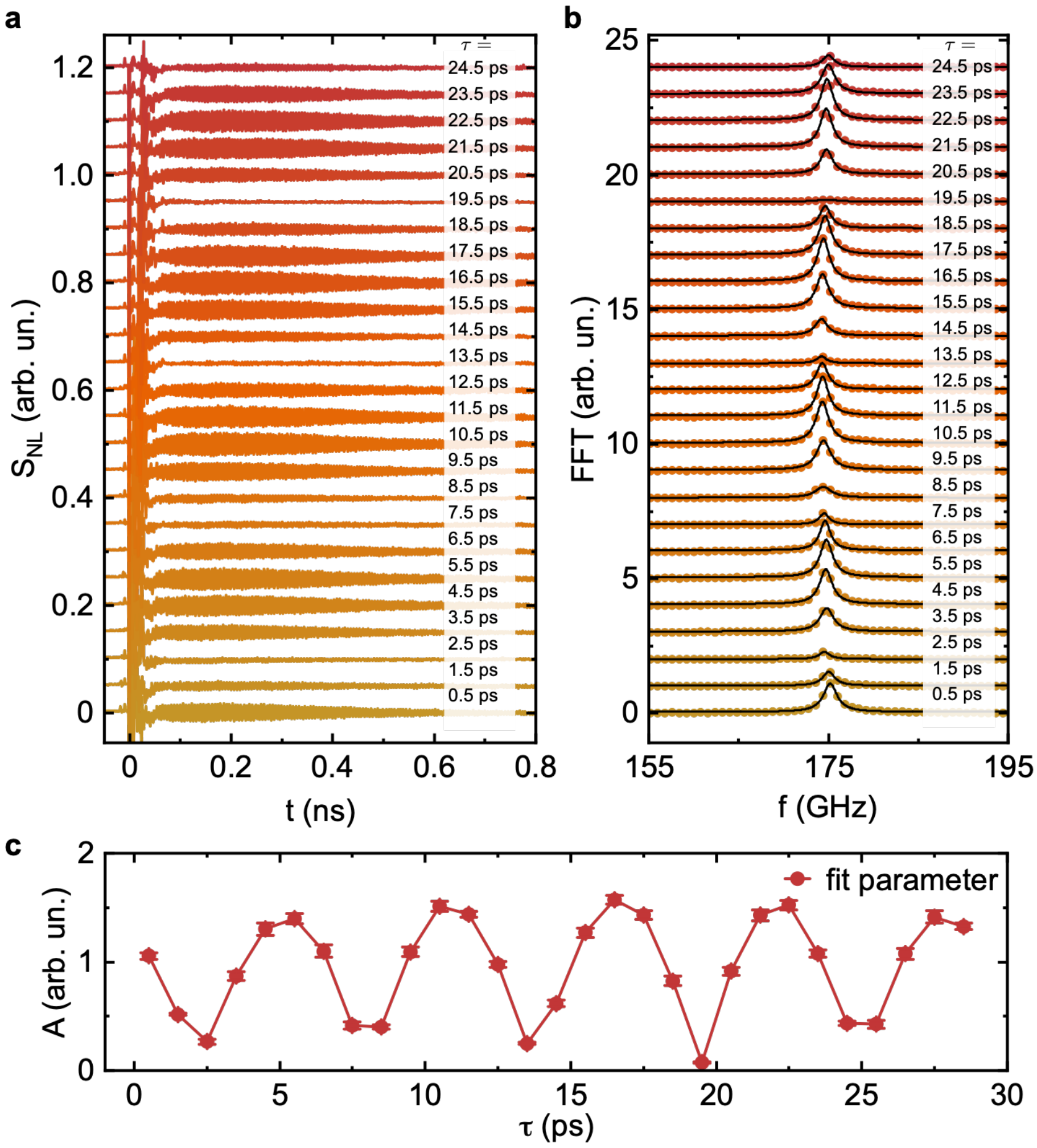

**Extended Data Figure 1. Nonlinear spin dynamics as a function of τ. a** Extracted one-dimensional nonlinear signals from Figure 2d for different delay times τ. **b** Fourier transform of the data shown in panel **a. c** Extracted amplitudes from the fits of the Fourier transforms in panel **b.**

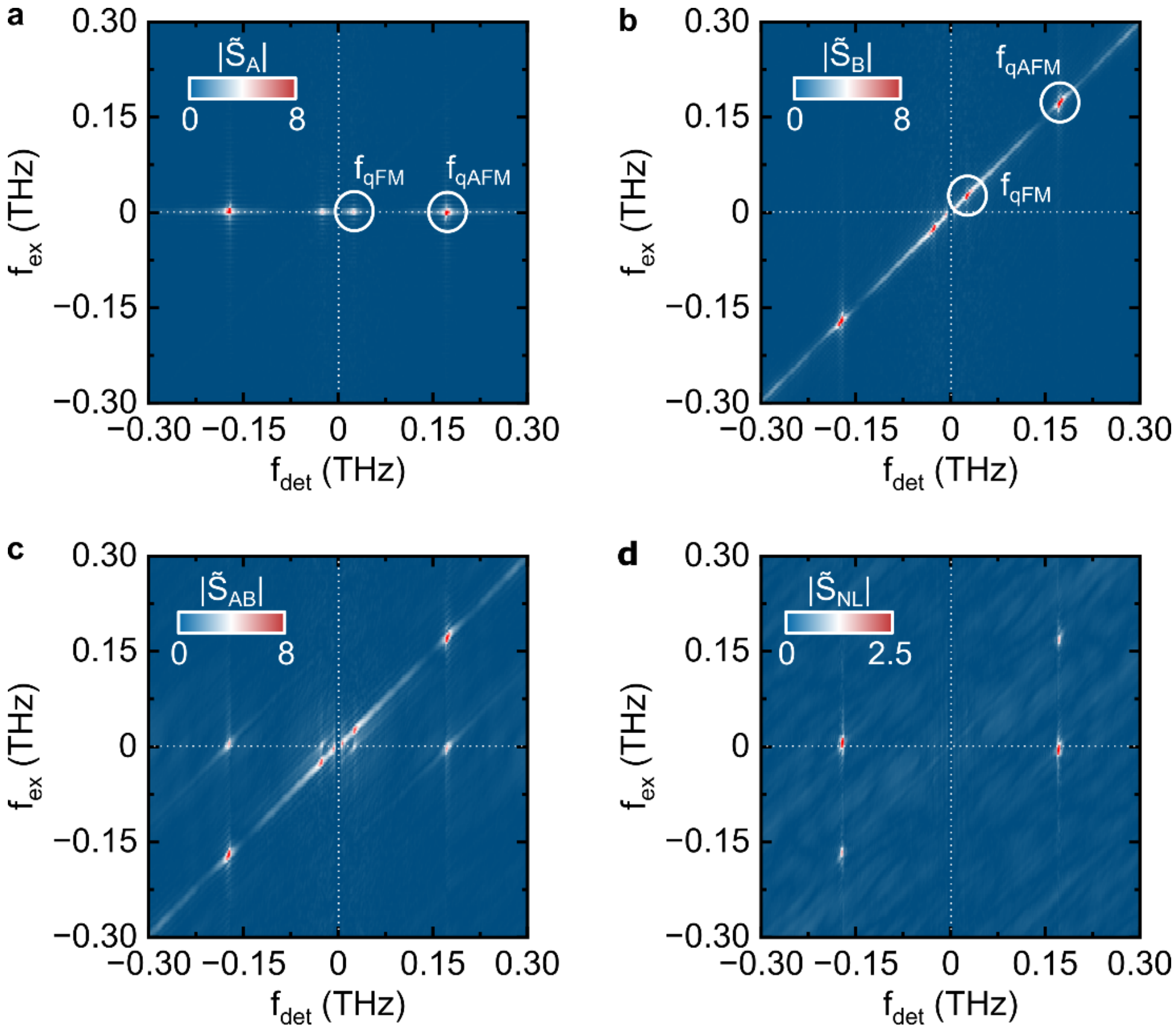

**Extended Data Figure 2. 2D-FFT of the 2D-spectroscopy signals. a-d** Two-dimensional Fourier-transform of the 2D-spectroscopy signals presented in Figure 2a-d. In the panels **a**-**c** both magnon modes ($f_{qFM}$ and $f_{qAFM}$), while in **d** only the qAFM mode appears.

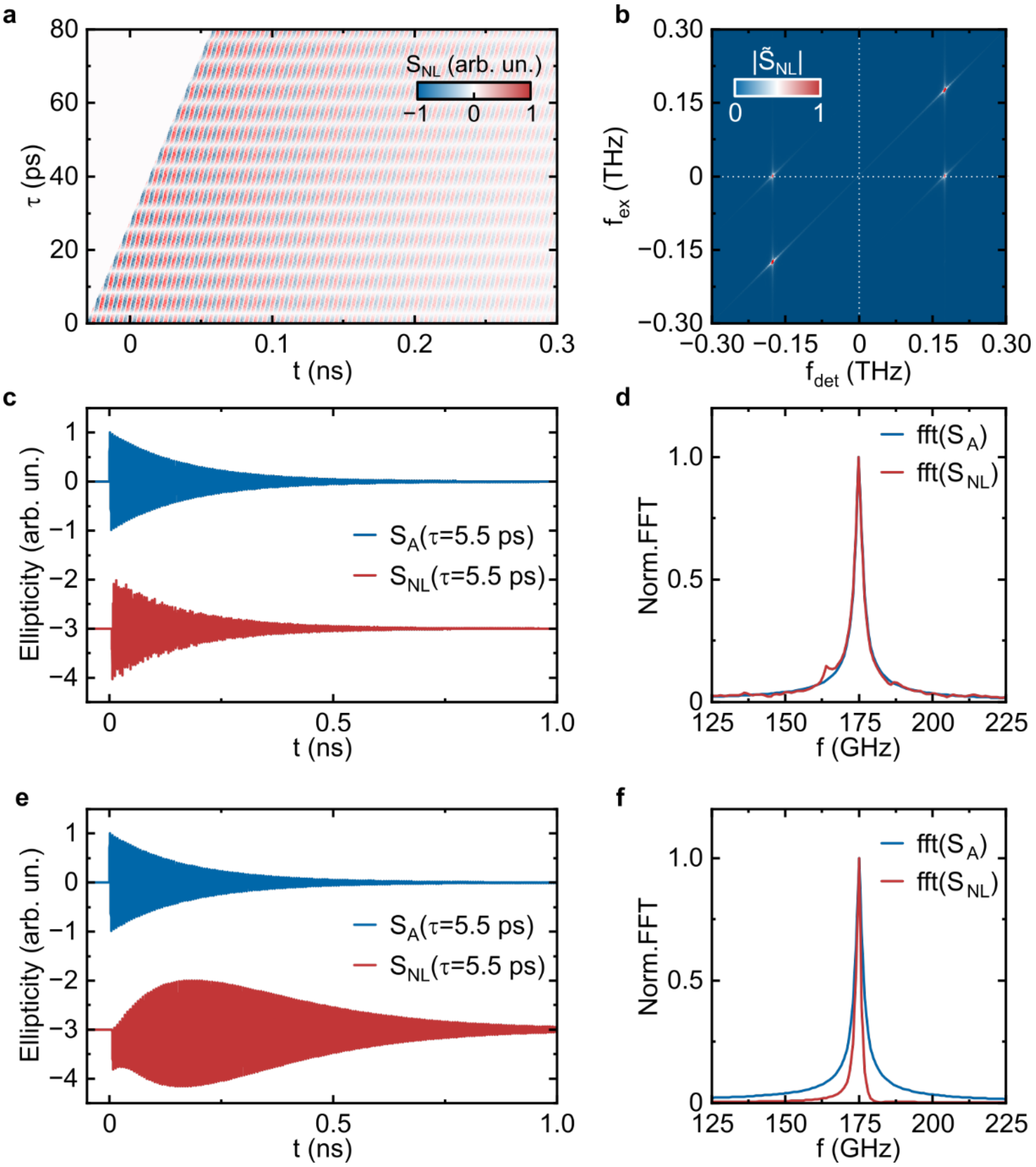

**Extended Data Figure 3. 2D-spectroscopy simulation of the mechanical Duffing oscillator.** **a** Two-dimensional nonlinear signal map $S_{NL}$ for the Duffing oscillator using Eq. (**Error! Reference source not found.**). **b** Fourier map of the simulated signal in **a** showing the PP and NR signatures, which are comparable to the experiment. **c** Signals $S_A$ and $S_{NL}$ in the absence of parametric pumping for inter-pump delay $\tau = 5.5ps$. **d** Fourier transform of the signals presented in **c**, which shows no change in the lifetime of the nonlinear signal. **e** One-dimensional signals $S_A$ and $S_{NL}$ in the case of parametric pumping for inter-pump delay $\tau = 5.5ps$. **f** Fourier transform of the signals **e** revealing lifetime shortening of the nonlinear signal.

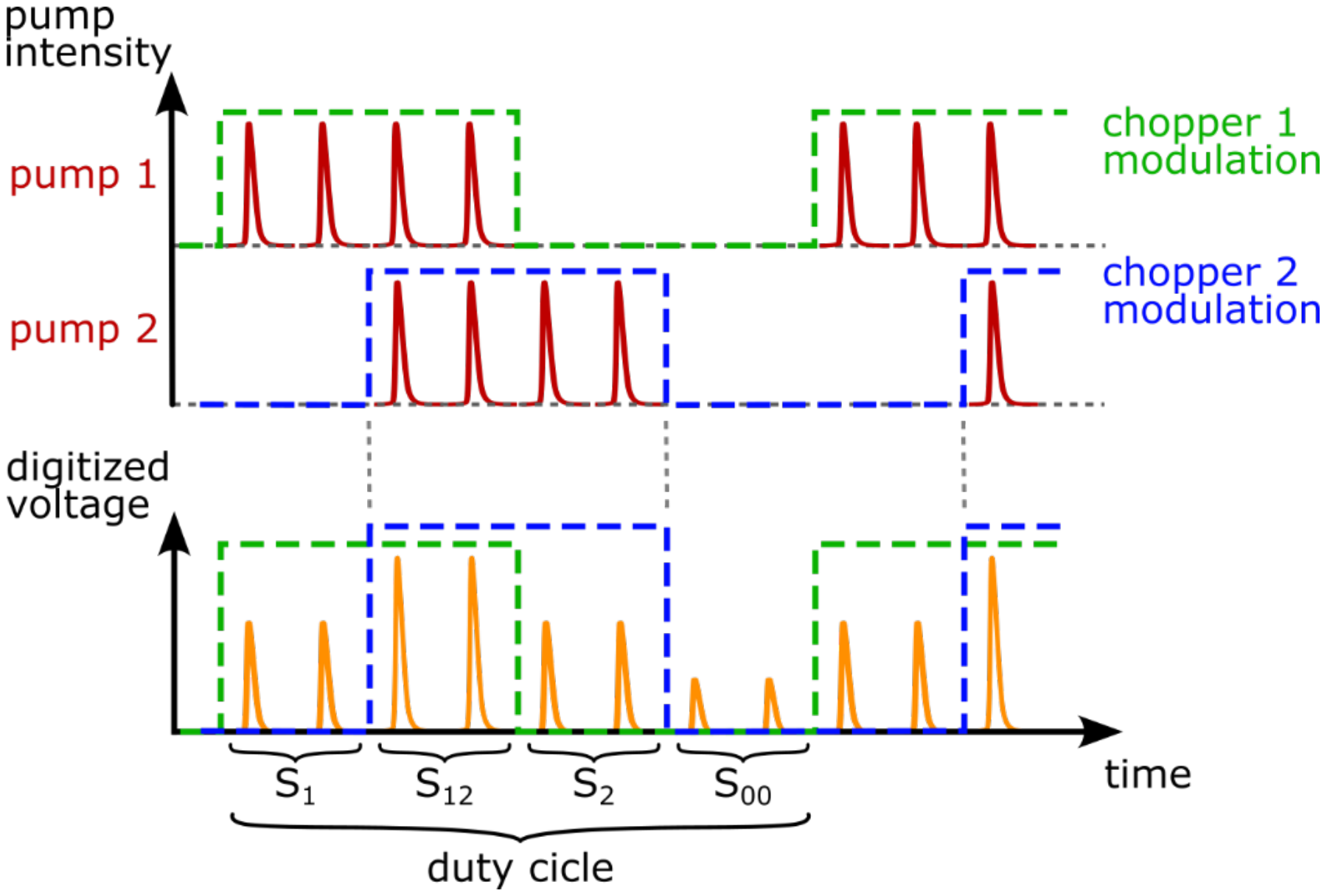

**Extended Data Figure 4. 2D-Spectroscopy modulation scheme.** Within a sequence, two phase-shifted optical choppers (green and blue) modulate the two pulse trains (red). Depending on which pulse combination reaches the sample (both pulses, either pulse blocked, or both blocked), the electronic signal generated in the balanced detection (orange) differs and can be assigned accordingly to the respective pulse combinations. The extracted signals $S_I$ (with (i = 1, 12, 2, 00)) are subsequently used for further analysis of the two-dimensional datasets.

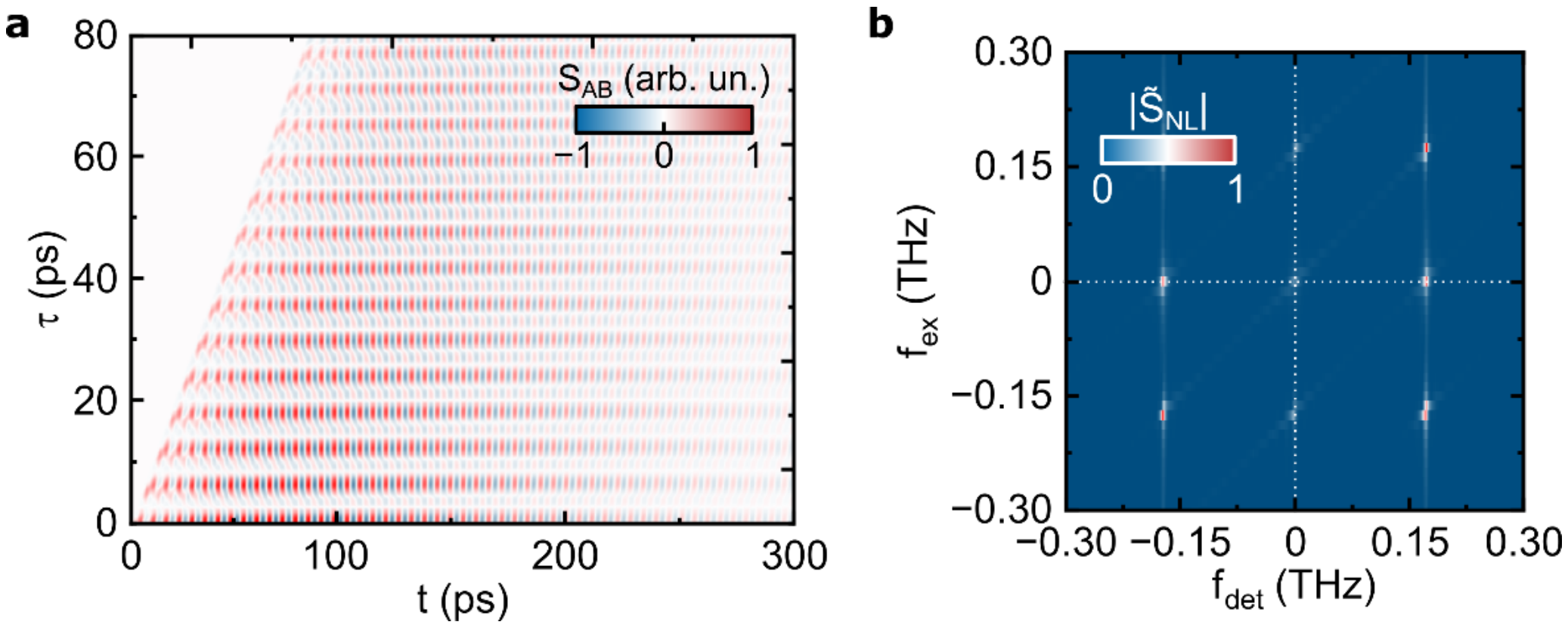

**Extended Data Figure 5. 2D-spectroscopy from two-sublattice spin dynamics.** **a** Two-dimensional map of the non-linear signal $S_{NL}$. **b** Fourier map of the simulated signal in **a.**

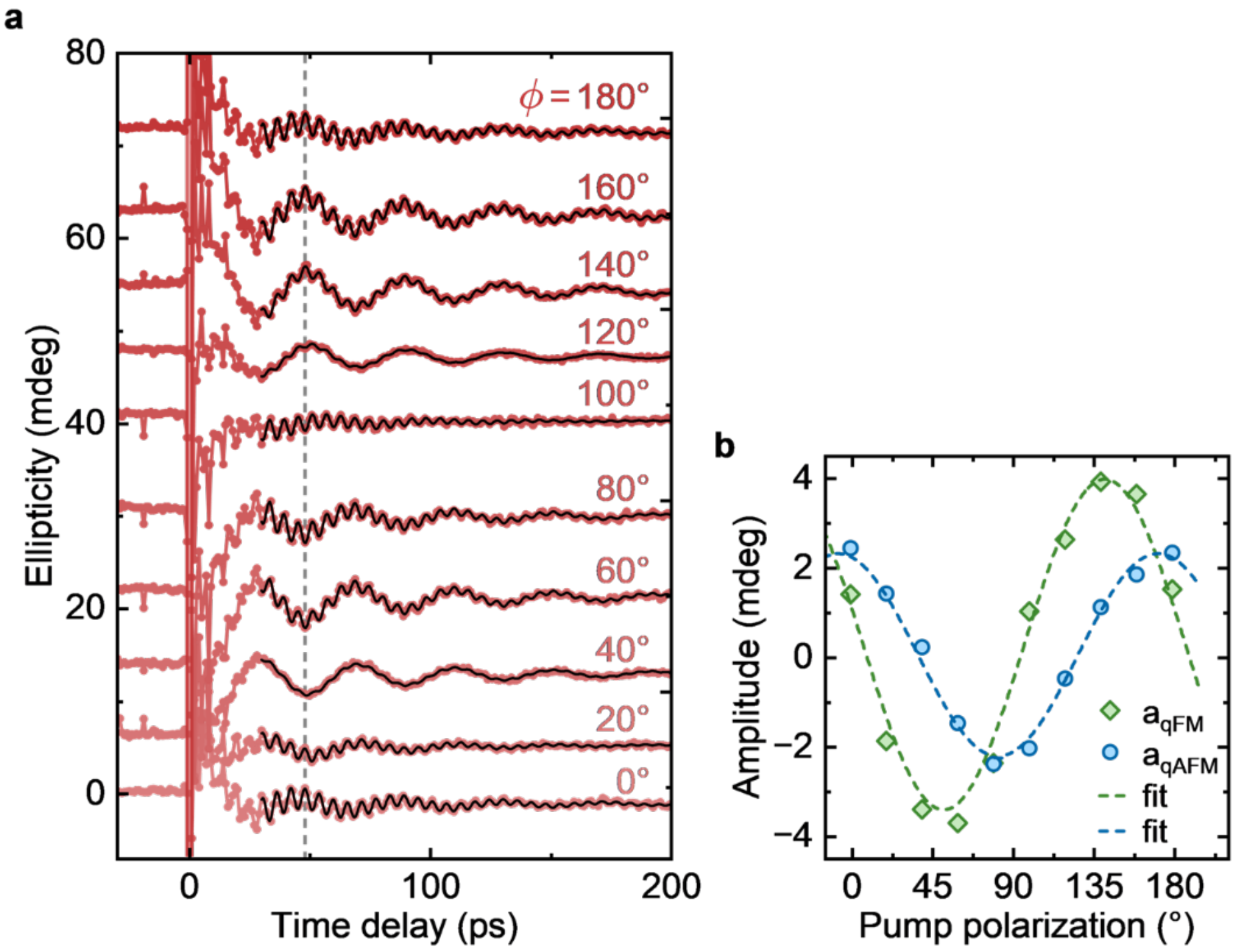

**Extended Data Figure 6. Spin dynamics induced by one excitation beam. a** Time-resolved measurements with only one excitation beam for different pump polarizations $\phi_1$ and their corresponding curve fits. The measurements and fits (Equation (**Error! Reference source not found.**)) are vertically offset for clarity. The pump beam polarization is $\phi_1 = 0°$. **b** Extracted oscillations amplitude induced by different pump polarization states. The dashed line corresponds to a fit using $sin(2\phi + \phi_0)$.

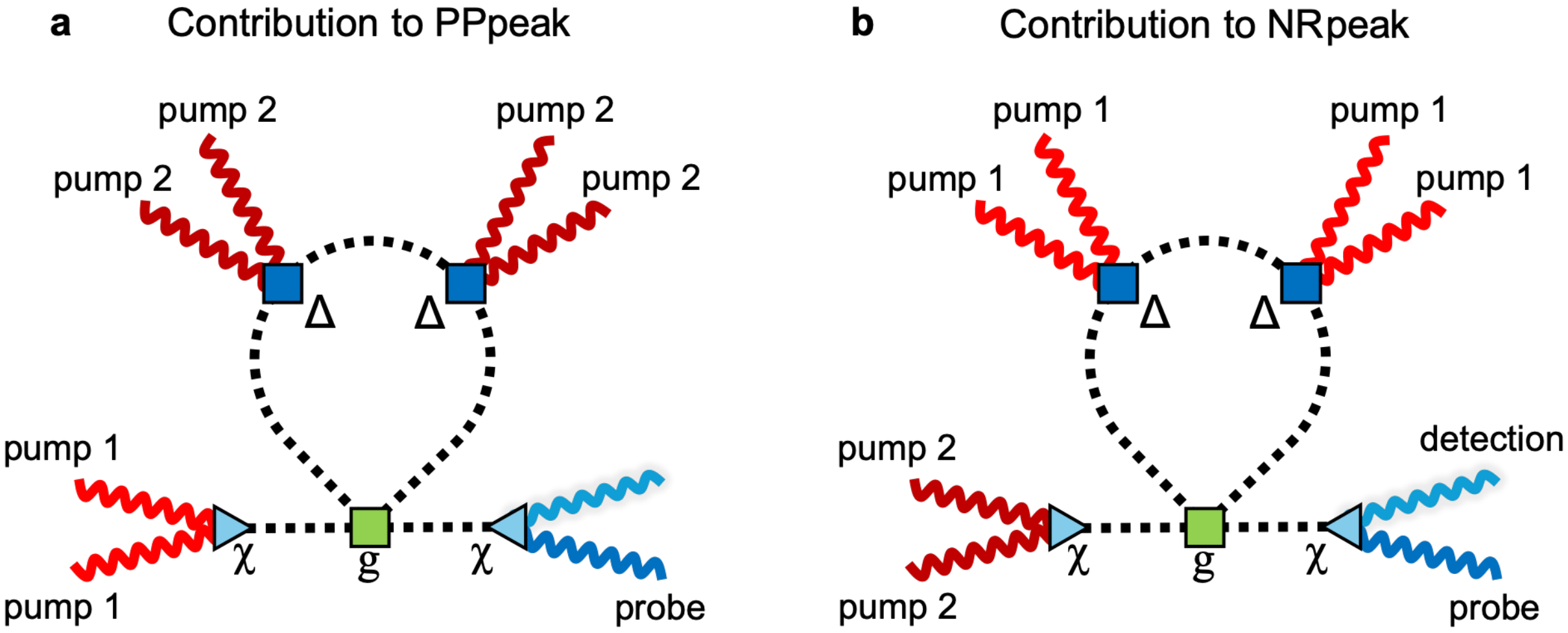

**Extended Data Figure 7**. **Tadpole-like diagrams for the light-induced magnon self-energy.** Dashed lines denote bare magnon propagators. Dark-blue wavy lines represent incoming probe photons, light-blue shaded wavy lines represent outgoing detected photons, and light-red and dark-red wavy lines represent photons from pump 1 and pump 2, respectively. The light-blue triangle denotes the Raman-like vertex $\chi$, the dark-blue square denotes the two-magnon two-photon scattering vertex $\Delta$, and the green square denotes the four-magnon anharmonic vertex $g$. Only the processes scaling as $\chi^{(7)}E1^4E1^2$ **a** and $\chi^{(7)}E1^2E1^4$ **b** contribute to the 2D map in the THz range, giving rise to the PP and the NR peaks, respectively. All permutations of pump 1, pump 2, and probe photons are included in the calculations.

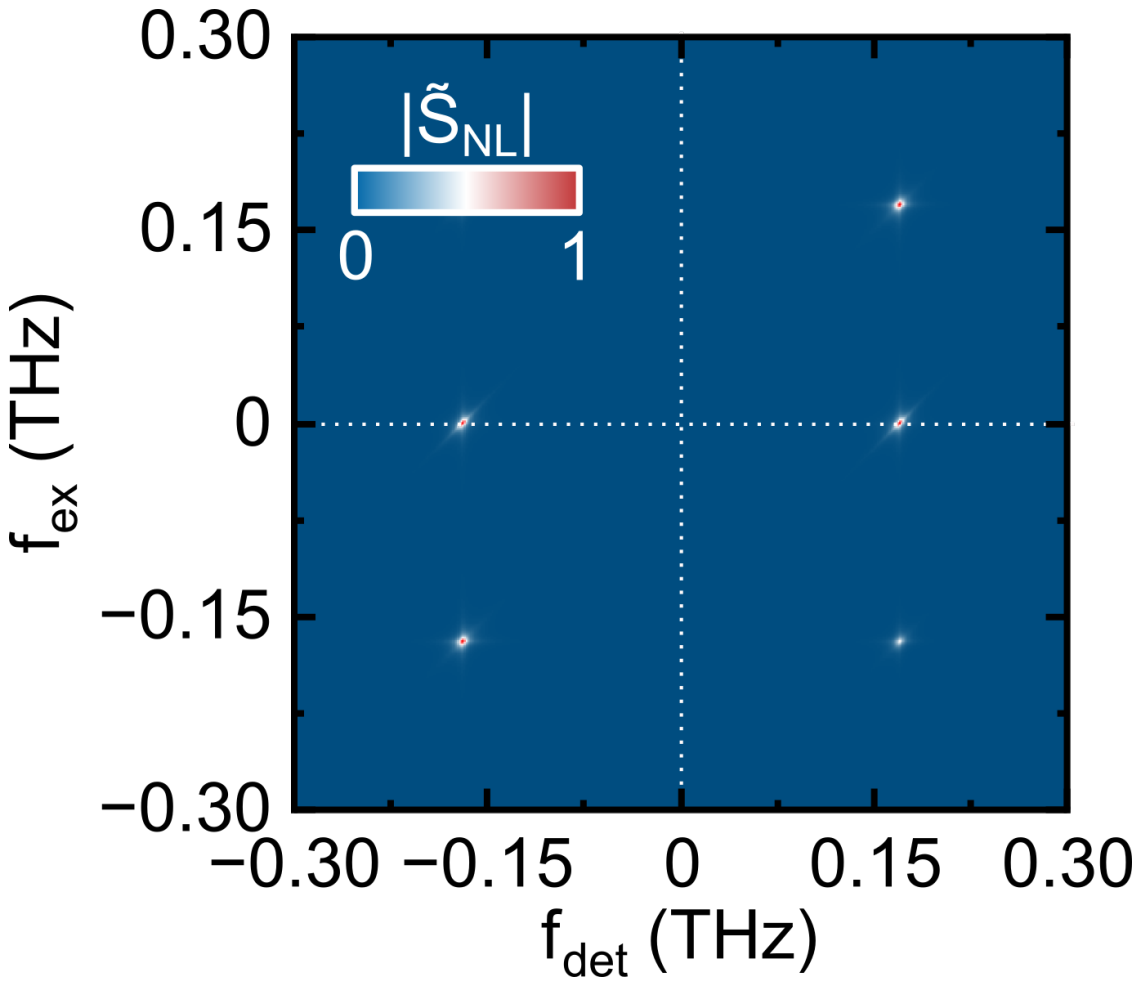

**Extended Data Figure 8. 2D-spectroscopy from diagrammatic theory**. Fourier map of the two-dimensional non-linear signal map obtained by means of the diagrammatic theory.